\documentclass[11pt,a4paper]{article}
\usepackage[T1]{fontenc}
\usepackage{lmodern,xcolor}
\usepackage{jheppub}
\usepackage{microtype,booktabs}
\definecolor{ink}{HTML}{095870}
\hypersetup{allcolors=ink,bookmarksnumbered=true,pdftitle={Analytic results for planar four-loop massless four-point integrals},pdfauthor={Long-Bin Chen}}
\renewcommand{\beforetochook}{\pagestyle{myplain}\pagenumbering{roman}\begingroup\renewcommand{\baselinestretch}{.93}\small}
\renewcommand{\afterTocRuleSpace}{\endgroup\clearpage}
\newcommand{\e}{\epsilon}
\newcommand{\dd}{\mathrm d}
\newcommand{\Q}{\mathbb Q}
\newcommand{\KK}{\mathbb Q(x,\epsilon)}
\newcommand{\arx}[1]{\href{https://arxiv.org/abs/#1}{arXiv:#1}}
\newcommand{\file}[1]{\texttt{\detokenize{#1}}}
\allowdisplaybreaks[1]
\title{Analytic results for planar four-loop massless four-point integrals}
\author{Long-Bin Chen}
\affiliation{School of Physics and Materials Science, Guangzhou University,\\
Guangzhou 510006, China}
\emailAdd{chenlb@gzhu.edu.cn}
\abstract{We calculate 493 planar four-loop Feynman integrals for massless four-particle scattering through the finite term in dimensional regularization. We solve canonical differential equations and determine the integration constants from regularity at the pseudothreshold and the values of simpler integrals. For 489 integrals, the results involve harmonic polylogarithms of the ratio of two Mandelstam invariants. For the four integrals in one nine-propagator sector, we express the results in terms of harmonic polylogarithms of a square-root variable. We also derive an identity relating three seven-propagator integrals in generic dimension.}
\begin{document}
\maketitle
\section{Introduction}\label{intro}
Massless $2\to2$ scattering amplitudes play a central role in precision studies of jet production at hadron colliders. For example, the amplitudes for $qg\to qg$ and $gg\to gg$ enter the virtual corrections to dijet production. The same amplitudes provide a means of studying the infrared structure of gauge theories and the high-energy limit of QCD. Their calculation requires massless four-point Feynman integrals. Once the overall scale is factored out, these integrals depend only on the ratio $x=t/s$ of Mandelstam variables. In the physical $s$ channel this ratio fixes the scattering angle in the partonic centre-of-mass frame.

At two loops, the planar double box~\cite{SmirnovDB} and the non-planar crossed double box~\cite{Tausk} were evaluated analytically using Mellin--Barnes representations. At higher loop orders, integration-by-parts (IBP) identities~\cite{CT,Laporta} reduce the problem to the calculation of master integrals, which satisfy differential equations in $x$~\cite{Kotikov,Remiddi,GR}. In a canonical basis the dimensional regulator $\e=(4-D)/2$ factors out of these equations~\cite{Henn}. For the planar three-loop master integrals, regularity at $u=0$ strongly constrains the integration constants~\cite{HSS}. Non-planar integrals were also needed for the full-colour three-loop four-gluon amplitude in $\mathcal N=4$ super Yang--Mills theory~\cite{HM}. The complete set of planar and non-planar three-loop master integrals was obtained in ref.~\cite{HMSW}. Applications in QCD include the three-loop amplitudes for $q\bar q\to\gamma\gamma$~\cite{AA}, four-quark scattering~\cite{QQ}, gluon scattering~\cite{GG} and quark--gluon scattering~\cite{QG}. At four loops, the planar four-gluon amplitude in $\mathcal N=4$ super Yang--Mills theory involves eight integrals~\cite{Bern}. The iterative formula of ref.~\cite{BDS} fixes its kinematic dependence through the finite part. Reference~\cite{Basso} predicts the four-point constant and reports agreement with an unpublished calculation using differential equations. A direct evaluation of all eight integrals by tropical subtraction~\cite{Salvatori} confirmed this prediction and verified the formula for arbitrary $t/s$ in the Euclidean region.

For the four-loop ladder family, canonical differential equations are available~\cite{BCP}. The scalar ladder has also been evaluated by integrated unitarity~\cite{Bargiela} and direct parametric integration~\cite{Cesinger}. Many of the single-scale integrals needed here occur in the calculation of four-loop massless form factors~\cite{LeeFF}.

In this paper we calculate 493 integrals in the six families of figure~\ref{fig:tops}, including their subtopologies. We determine the boundary constants from regularity at $u=0$ and the values of simpler integrals~\cite{HSS,Chen18,CW}. Two features of the four-loop calculation require particular care. A square root occurs in the differential equations for a nine-propagator sector shared by several families. We show why this square root drops out of the poles and finite parts of the higher sectors considered here. We also explain how to combine families when the same subtopology occurs with $s$ and $t$ interchanged.

Sections~\ref{sec:inventory} and~\ref{sec:systems} describe the integral families and the canonical differential equations. In section~\ref{sec:bnd} we obtain the solutions in terms of harmonic polylogarithms (HPLs)~\cite{HPL}. Section~\ref{sec:checks} presents analytic and numerical checks, including a comparison with the four-gluon amplitude.
\section{Kinematics and integral families}\label{sec:inventory}
We consider four incoming momenta satisfying
\begin{equation}
 p_i^2=0,\qquad p_1+p_2+p_3+p_4=0 .
\end{equation}
We define the Mandelstam variables and the dimensionless ratio $x$ by
\begin{equation}
 s=(p_1+p_2)^2,\qquad t=(p_1+p_3)^2,\qquad
 u=(p_1+p_4)^2=-s-t,\qquad x=\frac{t}{s}.
\end{equation}
We give our results in the Euclidean region $s<0$, $t<0$, where $x>0$. We set $-s=1$ after extracting the overall mass dimension.

\begin{figure}[t]
 \centering
 \includegraphics[width=.99\linewidth]{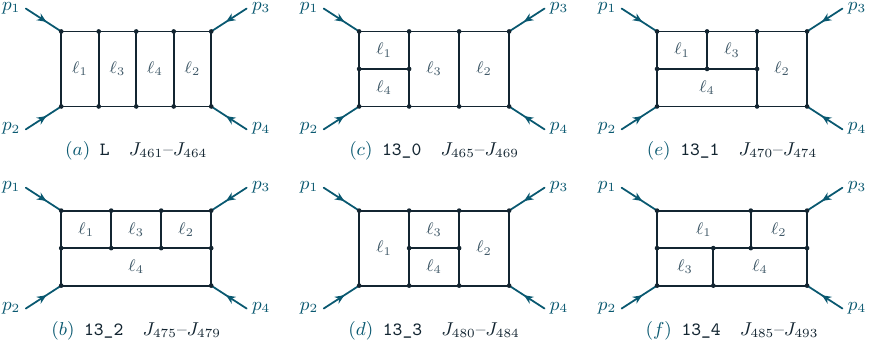}
 \caption{The six planar four-loop topologies with thirteen propagators retained in our calculation. All external momenta are incoming. The momentum of an internal line is the difference of the momenta assigned to its two neighbouring regions. The labels below each graph specify the family, sector and integral numbers. Dots and irreducible numerators are specified by the indices of the integrals.}
 \label{fig:tops}
\end{figure}

We use the same loop momenta $\ell_1,\ldots,\ell_4$ for all families. We label the four internal regions of the diagrams by $i=4,\ldots,7$, with momentum $\ell_{i-3}$ in region $i$. The inverse propagators are
\begin{align}
 Q_{0i}&=-\ell_{i-3}^2,&
 Q_{1i}&=-(\ell_{i-3}+p_1)^2,\nonumber\\
 Q_{2i}&=-(\ell_{i-3}+p_1+p_2)^2,&
 Q_{3i}&=-(\ell_{i-3}-p_3)^2,\nonumber\\
 Q_{ij}&=-(\ell_{i-3}-\ell_{j-3})^2,& &4\le i<j\le7.\label{props}
\end{align}
Equivalently, $Q_{ij}=-(X_j-X_i)^2$ with
\begin{equation}
 (X_0,\ldots,X_7)=(0,-p_1,-p_1-p_2,p_3,\ell_1,\ell_2,\ell_3,\ell_4).
\end{equation}
The four outer regions in figure~\ref{fig:tops} carry $X_0,X_1,X_2,X_3$ at the top, left, bottom and right, respectively. In particular, $Q_{02}=-s$ and $Q_{13}=-t$. The Feynman prescription $Q_{ij}-i0$ is understood.

Let $E$ denote the 22 pairs $(i,j)$ with $0\le i<j\le7$ and $j\ge4$, ordered lexicographically. We define the dimensionless integrals by
\begin{equation}\label{def}
 J(\boldsymbol\nu;x,\e)=
 (-s)^{\nu-8+4\e} e^{4\gamma_{\rm E}\e}
 \int\prod_{r=1}^4\frac{\dd^{D}\ell_r}{i\pi^{D/2}}\,
 \prod_{(i,j)\in E} Q_{ij}^{-\nu_{ij}},\qquad
 \nu=\sum_{(i,j)\in E}\nu_{ij}.
\end{equation}
A vanishing index removes a line and a negative index gives a numerator. The dimensionful integral is obtained by multiplying~\eqref{def} by $(-s)^{8-\nu-4\e}$ before expanding in $\e$.

We label the integrals $J_1,\ldots,J_{493}$ in order of increasing number of distinct propagators. Integrals with the same set of propagators belong to the same sector, irrespective of the powers of the propagators or the numerator. A dot denotes a propagator raised to the second power. A label of the form \file{n_k} specifies a sector with $n$ propagators. The integer $k$ distinguishes sectors with the same $n$. For example, \file{13_0} denotes the sector of figure~\ref{fig:tops}$(c)$ and contains $J_{465},\ldots,J_{469}$. We use \file{L} for sectors of the ladder family.

The product of the denominators of the scalar ladder $J_{461}$ is
\begin{equation}
 Q_{04}Q_{05}Q_{06}Q_{07}Q_{14}Q_{24}Q_{25}Q_{26}Q_{27}Q_{35}Q_{46}Q_{57}Q_{67}.
\end{equation}
The other three integrals in this sector, $J_{462}$, $J_{463}$ and $J_{464}$, contain the numerators $Q_{34}$, $Q_{36}$ and $Q_{16}$, respectively. In family $f$, squaring $Q_{45}$ in the scalar integral $J_{485}$ gives $J_{486}$. Such integrals with raised indices arise naturally on differentiating with respect to $x$.

\begin{table}[t]
\centering
\begin{tabular}{@{}lrrrrrrrrrr@{}}
\toprule
Lines &5&6&7&8&9&10&11&12&13& Total\\
\midrule
Sectors &1&9&36&63&61&43&28&8&6&255\\
Integrals &2&9&40&91&119&87&91&21&33&493\\
\midrule
Ladder sectors &1&6&15&12&13&1&4&0&1&53\\
Ladder integrals &2&6&17&14&28&3&14&0&4&88\\
\bottomrule
\end{tabular}
\caption{Distribution by number of distinct denominators. The first two rows include all families. The last two give the subset belonging to the ladder family. A squared propagator counts as one line.}
\label{tab:census}
\end{table}
Table~\ref{tab:census} gives the number of sectors and integrals for each number of propagators. In total, 40 of the 493 integrals contain irreducible numerators. We have identified sectors related by changes of the loop momenta and by rotations and reflections of the external legs. Some of these permutations interchange $s$ and $t$. Denoting the sum of the indices of $J_i$ by $\nu_i$ and keeping $-s$ as the reference scale in~\eqref{def}, we obtain
\begin{equation}\label{cross}
 J_i(x,\e)\ \xrightarrow{\ s\leftrightarrow t\ }\ x^{8-\nu_i-4\e}J_i(1/x,\e).
\end{equation}
Thus even at a fixed order in $\e$ the crossed result receives contributions from lower orders through the expansion of $x^{-4\e}$. Even within a single sector, crossing can move a dot to another line. For example, $J_{487}(x,\e)=x^{-6-4\e}J_{486}(1/x,\e)$. We keep both integrals at fixed $x$.
\section{Canonical basis and differential equations}\label{sec:systems}
\subsection{Differentiation and IBP reduction}
To differentiate with respect to $x$ we vary $t$ at fixed $s$. We eliminate $p_4$ by momentum conservation and write
\begin{equation}
 x\frac{\partial}{\partial x}=
 \frac{(1+x)p_1^\mu+x p_2^\mu+(1+2x)p_3^\mu}{2(1+x)}
 \frac{\partial}{\partial p_3^\mu}.
\end{equation}
The vector multiplying the derivative is orthogonal to both $p_3$ and $p_4$. Hence the differentiation preserves the on-shell conditions. Of the denominators in~\eqref{props}, only $Q_{3i}$ with $4\le i\le7$ depend on $p_3$. Acting on $1/Q_{3i}$ gives a squared propagator multiplied by a scalar product of the loop and external momenta.

We reduce the resulting integrals by IBP identities. We use Kira~\cite{Kira} to generate reduction equations and perform the reduction sector by sector. For the larger systems we evaluate the equations at rational values of $x$ and $\e$ over finite fields and reconstruct the rational coefficients. We check the reconstructed results at additional points. For the ladder family we use the symmetry-reduced system of 88 master integrals given in ref.~\cite{BCP}, with the normalization adjusted to~\eqref{def}. That system has 54 sectors at fixed external ordering. In table~\ref{tab:census} we count the two five-line sectors related by $s\leftrightarrow t$ only once, leaving 53 ladder sectors. We retain both integrals, $J_1$ and $J_2$, in the same orientation.

For 73 integrals in 71 single-scale sectors outside the ladder family, we use the tables of ref.~\cite{LeeFF} (TTP23-034). At unit scale the conversion factor from their conventions to~\eqref{def} is $(-1)^\nu e^{4\gamma_{\rm E}\e}/\Gamma(1-\e)^4$. For integrals depending on $t$ alone we then restore the factor $x^{8-\nu-4\e}$. We also recover the poles and finite parts of these integrals in the common system of differential equations described below.

For a given family, we collect the master integrals in a column $r$ and write
\begin{equation}
 \Delta=2x(1+x)\frac{\partial}{\partial x},\qquad \Delta r=D_r(x,\e)r .
\end{equation}
This choice removes the kinematic denominator in the momentum derivative. We order the integrals according to the number of propagators. The matrix $D_r$ is then block triangular, and the inhomogeneous terms in the equations for a given sector involve only simpler integrals.

\subsection{Choice of the basis}
We choose a basis $f$ of integrals of uniform transcendental weight (UT). The differential equations then take canonical form~\cite{Henn,LeeDE}. For most sectors we find
\begin{equation}\label{twoletters}
 \frac{\partial f}{\partial x}=\e\left(\frac{X}{x}+\frac{Y}{1+x}\right)f ,
\end{equation}
where $X$ and $Y$ are constant rational matrices. The singular points $x=0,-1,\infty$ correspond to $t=0$, $u=0$ and $s=0$, respectively. Equation~\eqref{twoletters} has the same form as the equations for the planar three-loop integrals~\cite{HSS}.

An exception occurs for the nine-propagator sector \file{9_46}. Its scalar integral $J_{258}$ has the denominator
\begin{equation}\label{nineden}
 Q_{04} Q_{15} Q_{26} Q_{37} Q_{45} Q_{46} Q_{47} Q_{56} Q_{67} .
\end{equation}
We obtain $J_{259}$, $J_{260}$ and $J_{261}$ by squaring $Q_{67}$, $Q_{46}$ and $Q_{26}$, respectively. In this sector the transformation to a canonical basis involves $\sqrt{-x}$. We choose the branch
\begin{equation}
 z=i\sqrt{x},\qquad \sqrt{x}>0,\qquad \log x=2\log z-i\pi .
\end{equation}
In terms of $z$ the transformation is rational. Since $1+x=(1+z)(1-z)$, we can combine all the sectors into one system,
\begin{equation}\label{canonical}
 \dd f=\e\left[A\,\dd\log z+C\,\dd\log(1+z)+B\,\dd\log(1-z)\right]f .
\end{equation}
For a family satisfying~\eqref{twoletters} we simply have $A=2X$ and $B=C=Y$.

In practice we first put the homogeneous part of the equations into canonical form. This part can be obtained on the maximal cut. In order to determine the terms proportional to master integrals of subtopologies, we write $r=T f$. Substituting into the original equations we obtain
\begin{align}
 D_r T&=\Delta T+\e T\,\mathcal P(A,C,B),\nonumber\\
 \mathcal P(A,C,B)&=(1-z^2)A+z(1-z)C-z(1+z)B ,
 \qquad \Delta=z(1-z^2)\partial_z .\label{poly}
\end{align}
Suppose the top-sector integrals $t_{\rm top}$ already satisfy
$\Delta t_{\rm top}=\e\mathcal P_t t_{\rm top}+H s_{\rm low}$, where $s_{\rm low}$ is a canonical basis of the subtopologies with matrix $\mathcal P_s$. We add a linear combination $L s_{\rm low}$ to $t_{\rm top}$. The condition on $L$ is
\begin{equation}\label{couple}
 H+\Delta L+\e L\mathcal P_s-\e\mathcal P_t L=\e\mathcal P(A',C',B').
\end{equation}
Here $A',C',B'$ are the unknown constant off-diagonal blocks. We use the poles of $H$ to choose a rational ansatz for $L$. We match the highest poles first and determine the remaining coefficients from the uncut reductions. We give details of a ten-line example in appendix~\ref{app:assembly}.

\subsection{An example with eight propagators}\label{sec:833}
To illustrate the calculation, we consider the sector \file{8_33}, which contains the scalar integral $J_{104}$ and the integral $J_{105}$ with a dot on $Q_{04}$. We also need the integral with a dot on $Q_{27}$, denoted by $\widetilde J_{104}$, and the six-propagator integral $J_{11}$. With $-s=1$ and the measure
\[
 \dd\mu_4=e^{4\gamma_{\rm E}\e}
       \prod_{r=1}^4\frac{\dd^D\ell_r}{i\pi^{D/2}},
\]
the four integrals are
\begin{align}
 J_{104}&=\int\frac{\dd\mu_4}{Q_{04}Q_{05}Q_{16}Q_{27}Q_{36}Q_{46}Q_{56}Q_{67}},\nonumber\\
 J_{105}&=\int\frac{\dd\mu_4}{Q_{04}^{\,2}Q_{05}Q_{16}Q_{27}Q_{36}Q_{46}Q_{56}Q_{67}},\nonumber\\
 \widetilde J_{104}&=\int\frac{\dd\mu_4}{Q_{04}Q_{05}Q_{16}Q_{27}^{\,2}Q_{36}Q_{46}Q_{56}Q_{67}},\nonumber\\
 J_{11}&=\int\frac{\dd\mu_4}{Q_{04}Q_{25}Q_{46}Q_{47}Q_{56}Q_{57}} .
 \label{eight}
\end{align}
In $J_{104}$ the pairs $(Q_{04},Q_{46})$ and $(Q_{05},Q_{56})$ form two one-loop bubbles. Integrating over $\ell_1$ and $\ell_2$ gives a factor $G(1,1)^2/Q_{06}^{2\e}$, apart from the exponential in the measure. The function $G$ is given in~\eqref{bubble}. The remaining two-loop integral has a propagator of non-integer power $2\e$.

We choose the dot on $Q_{27}$ for the differential equations. Together with the single-scale integral $J_{11}$ we obtain the canonical basis
\begin{align}
 f_1&=\frac{4\e^2(2\e-1)^3(4\e-1)(5\e-3)(5\e-2)(5\e-1)}{3\e-1}\,J_{11},\nonumber\\
 f_2&=4\e^4(2\e-1)^3(5\e-1)\,J_{104},\nonumber\\
 f_3&=-4x\e^5(2\e-1)^2\,\widetilde J_{104} .\label{basis833}
\end{align}
The powers of $\e$ cancel the poles of the three integrals. The factor $x$ in $f_3$ cancels the factor $1/x$ in the leading term of $\widetilde J_{104}$. The matrices in~\eqref{twoletters} are
\begin{equation}\label{mat833}
 X=\begin{pmatrix}0&0&0\\1&-3&-2\\0&0&-2\end{pmatrix},
 \qquad
 Y=\begin{pmatrix}0&0&0\\-1&-1&2\\-1&-1&2\end{pmatrix}.
\end{equation}
Using IBP identities to move the dot back to $Q_{04}$, we find
\begin{equation}\label{dot}
 J_{104}=\frac{f_2}{4\e^4(2\e-1)^3(5\e-1)},\qquad
 J_{105}=\frac{f_1-3f_2-6f_3}{72x\e^5(1-2\e)^2}.
\end{equation}
In particular, omitting the single-scale integral would change even the leading pole of $J_{105}$. We will determine the integration constants of this example in the next section.

\subsection{Combining families and counting master integrals}\label{sec:combine}
A subtopology can appear in several IBP reductions. To identify equivalent integrals, we compare the propagators and their powers after shifts of the loop momenta. We also compare the Symanzik polynomials under permutations of Feynman parameters. For integrals represented by different linear combinations of master integrals, differentiating the relation generates further identities.

Among the 493 integrals in table~\ref{tab:census} we find three identities that hold as meromorphic functions of $D$,
\begin{equation}\label{three}
 J_2=J_1,\qquad J_{11}=J_6,\qquad
 J_{32}=-2J_{21}+\frac{1-2\e}{1-3\e}J_{24}.
\end{equation}
The first follows by relabelling the loop and external momenta. The second follows from a permutation of six Feynman parameters. The last relation connects three distinct seven-line sectors. To obtain it we integrate out one-loop bubbles and use a dimensional recurrence for the remaining integrals. We outline the derivation and the counting of independent integrals in appendix~\ref{sec:rank}. We keep the original numbering so that each sector can be used separately.

We count linear relations over $\KK$ at generic $x$ and $D$, with all integrals evaluated at the same argument $x$. Eliminating $J_2$, $J_{11}$ and $J_{32}$ leaves 490 independent integrals. This set is not closed under differentiation. In table~\ref{tab:census} we need only one representative of two topologies related by $s\leftrightarrow t$. In the IBP reduction of a derivative, however, both orderings can occur at the same kinematic point.

Consider, for example, the single-scale integral $J_{113}$ of appendix~\ref{app:bc}. Its eight propagators have unit powers and the external momentum flowing through the graph is $p_1+p_2$. With the normalization of~\eqref{def}, the original integral and the one with $s$ and $t$ interchanged are, respectively,
\begin{equation}\label{crosscount}
 J_{113}(x,\e)=C_{113}(\e),\qquad
 x^{-4\e}J_{113}(1/x,\e)=x^{-4\e}C_{113}(\e).
\end{equation}
One calculation gives both results. At generic $D$, however, $x^{-4\e}$ is not a rational function of $x$ and $\e$, so the two integrals are linearly independent over $\KK$. For two-scale integrals crossing also changes the argument from $x$ to $1/x$ as in~\eqref{cross}.

We first combine the reductions for the six families of figure~\ref{fig:tops} and the two subtopologies $d_2$ and $f_2$ of ref.~\cite{Bern}. At fixed external ordering we obtain 716 master integrals. We can express 472 of the 490 independent integrals in this basis. We add the remaining $490-472=18$ integrals listed in table~\ref{tab:18}. Differentiating the resulting set of 734 integrals requires five more master integrals. A second differentiation adds three more. The system then closes with $734+5+3=742$ integrals.

The transformation to the UT basis is invertible over $\Q(z,\e)$, with $z^2=-x$. The original integrals and their $x$ derivatives have rational reductions over $\KK$. In our choice of basis, 192 of the 493 integrals are proportional to a single UT integral. The other 301 involve several UT integrals, as illustrated by $J_{105}$ in~\eqref{dot}. In appendix~\ref{sec:closure} we check directly that the 493 integrals and their derivatives span the full 742-dimensional system. The count is specific to our choice of integrals and does not establish completeness for arbitrary propagator powers and numerators in all planar sectors.
\section{Boundary conditions and analytic solution}\label{sec:bnd}
\subsection{Regularity at \texorpdfstring{$s+t=0$}{s+t=0}}
Once the differential equations are in canonical form, we expand $f$ in $\e$ and solve the equations order by order. We choose $x=0$ as the lower integration limit. Since the integrals generally contain powers of $\log x$, we define the boundary constants $b_n$ by the leading term in the expansion at small $x$,
\begin{equation}\label{tangent}
 f(x,\e)=\bigl(1+O(x)\bigr)x^{\e X} b(\e),\qquad
 b(\e)=\sum_{n\ge0}\e^n b_n .
\end{equation}
For the system in $z$, we replace $O(x)$ by $O(z)$ and set $X=A/2$. Thus $b_n$ is the term independent of $\log x$ at leading power in the coefficient of $\e^n$.

In the planar ordering of figure~\ref{fig:tops} there is no physical $u$-channel cut. We impose regularity of the canonical integrals at the pseudothreshold $x=-1$ on both continuations from $x>0$, following ref.~\cite{HSS}. This condition fixes most of the integration constants. To illustrate this constraint, consider again the example in~\eqref{mat833}. The combination multiplying $1/(1+x)$ in the last two equations has to vanish at $x=-1$,
\begin{equation}\label{regsmall}
 \left.(-f_1-f_2+2f_3)\right|_{x=-1}=0.
\end{equation}
The first integral $f_1$ is independent of $x$. Successive one-loop integrations give
\begin{align}
 J_{11}&=e^{4\gamma_{\rm E}\e}G(1,1)^2G(1,2\e)G(3\e-1,1),\nonumber\\
 G(a,b)&=\frac{\Gamma(a+b-h)\Gamma(h-a)\Gamma(h-b)}
 {\Gamma(a)\Gamma(b)\Gamma(2h-a-b)},\qquad h=D/2 .\label{bubble}
\end{align}
It follows from~\eqref{basis833} that $f_1=1-\e^2\pi^2/3+O(\e^3)$.

Writing $b_0=(1,c_2,c_3)^{\rm T}$, we obtain $-1-c_2+2c_3=0$ from~\eqref{regsmall}. A second condition follows from the imaginary part at the next order. In fact, the term proportional to $\log(1+x)$ vanishes since $Yb_0=0$. The remaining logarithm is $\log x=\pm i\pi$ at the pseudothreshold. Its coefficient in~\eqref{regsmall} gives $-1+3c_2-2c_3=0$. We thus find $c_2=c_3=1$ without calculating either of the two eight-line integrals at a special point.

At higher orders we proceed in the same way. We continue from $x>0$ to $x=-1$ above and below the origin, so that $\log x=\log(-x)\pm i\pi$. Setting $v=-x$, we integrate the differential equations from $v=0$ to $v=1$ with the kernels $\dd v/v$ and $\dd v/(1-v)$ and the matrices $X$ and $-Y$. We use shuffle identities to separate the endpoint logarithms and denote the constant term of the resulting transport matrix by $\Phi(\e)$. We reduce the multiple zeta values at $v=1$ using the tables of ref.~\cite{MZV}. The two regularity conditions are
\begin{equation}
 Y\Phi(\e)\exp(\pm i\pi\e X)b(\e)=0 .\label{two}
\end{equation}
The $b_n$ are real in the Euclidean region for the system~\eqref{twoletters}, so the two equations are complex conjugates. Since $\Phi(\e)=1+O(\e^2)$, the real part at order $\e^n$ and the imaginary part at order $\e^{n+1}$ give
\begin{equation}\label{eq:regstack}
 Y b_n=r_n,\qquad Y X b_n=s_n .
\end{equation}
Here $r_n$ and $s_n$ are known vectors obtained by inserting $b_0,\ldots,b_{n-1}$ in~\eqref{two} and moving their contributions to the right-hand side. In the second equation we have divided out the factor $\pm\pi$. In particular, $r_0=s_0=0$.

For the example in section~\ref{sec:833}, let $b_{n,i}$ be the constant for $f_i$ at order $\e^n$. We know $b_{n,1}$ from~\eqref{bubble}. Integrating twice gives $\Phi(\e)=1+\e^2\zeta_2(YX-XY)+O(\e^3)$. Inserting $b_0=(1,1,1)^{\rm T}$, $b_1=0$ and $b_{2,1}=-\pi^2/3$ into~\eqref{two}, we find
\[
 -b_{2,2}+2b_{2,3}=-\frac{13\pi^2}{3},\qquad
 3b_{2,2}-2b_{2,3}=\frac{23\pi^2}{3}.
\]
Solving order by order gives
\begin{equation}\label{examplebound}
 b_0=(1,1,1)^{\rm T},\qquad b_1=0,\qquad
 b_2=\frac{\pi^2}{3}(-1,5,-4)^{\rm T},\qquad
 b_3=-\frac{\zeta_3}{3}(166,82,136)^{\rm T}.
\end{equation}

For the complete calculation we first determine the constants common to several families. In addition to regularity, we use the rational leading coefficients of single-scale integrals, the Gamma functions in~\eqref{gamma} and six relations between single-scale integrals. Five of the relations follow from explicit Gamma functions and the sixth from a two-loop propagator integral. We then apply~\eqref{eq:regstack} to the three systems needed for the 18 additional integrals. The first is the eight-line example $J_{104},J_{105}$ of section~\ref{sec:833} (\file{8_33}). The other two are the eleven-line sectors of $J_{385},J_{386},J_{387}$ (\file{11_10}) and $J_{399},J_{400},J_{401}$ (\file{11_14}), together with their subtopologies. In each case the two regularity conditions fix all remaining constants, as detailed in appendix~\ref{app:bc}.

For all 742 canonical integrals we verified that the coefficient of $\e^n$ in the boundary value has weight $n$ through $n=8$. Each integration in~\eqref{canonical} raises the weight by one, so this property holds for the full solution through the same order. In addition to products of ordinary zeta values, the result at weight eight contains
\begin{equation}
 \zeta_{5,3}=\sum_{n>m\ge1}\frac{1}{n^5m^3}.
\end{equation}

\subsection{Solution in terms of harmonic polylogarithms}
We follow the conventions of ref.~\cite{HPL},
\begin{align}
 H_{a,\vec w}(x)&=\int_0^x \dd v\,h_a(v)H_{\vec w}(v),&
 H_{\underbrace{\scriptstyle 0,\ldots,0}_{n}}(x)&=\frac{\log^n x}{n!},\nonumber\\
 h_0(v)&=\frac1v,&
 h_{-1}(v)&=\frac1{1+v},\qquad h_1(v)=\frac1{1-v},
\end{align}
where $H_{\varnothing}=1$. The integral definition applies to words containing at least one nonzero index. The second formula defines the words consisting entirely of zeros. We write $f=\sum_{n\ge0}\e^n f^{(n)}$. In particular, $H_{-1}(x)=\log(1+x)$. The first three terms of the solution of~\eqref{twoletters} are
\begin{align}
 f^{(0)}={}&b_0,\qquad
 f^{(1)}=b_1+(H_0 X+H_{-1}Y)b_0,\nonumber\\
 f^{(2)}={}&b_2+(H_0 X+H_{-1}Y)b_1 \nonumber\\
 &+\left(H_{0,0}X^2+H_{0,-1}XY+H_{-1,0}YX+H_{-1,-1}Y^2\right)b_0 .
\end{align}
Here and below $H_{\vec w}$ without an argument stands for $H_{\vec w}(x)$. For example, inserting~\eqref{examplebound} gives
\begin{align}
 f_2={}&1-4\e H_0+\e^2\left(16 H_{0,0}+\frac{5\pi^2}{3}\right)\nonumber\\
 &-\e^3\left(56H_{0,0,0}+8H_{-1,0,0}
 +\frac{8\pi^2}{3}H_0+4\pi^2 H_{-1}+\frac{82}{3}\zeta_3\right)+O(\e^4).
 \label{f2series}
\end{align}
The potential singularity of the third-order term at $x=-1$ cancels between $H_{-1,0,0}$ and $H_{-1}$, since $H_{0,0}(-1)=-\pi^2/2$. This cancellation can be checked directly by differentiation.

\subsection{The nine-propagator sector with a square root}
For the four integrals $J_{258},\ldots,J_{261}$ defined by~\eqref{nineden} and the corresponding squared propagators, we use HPLs of $z=i\sqrt{x}$. To use the boundary constants in~\eqref{tangent}, we must account for the phase in $H_0(z)=\frac12\log x+i\pi/2$ on our branch. In the standard HPL convention the boundary vector becomes
\begin{equation}
 \widehat b(\e)=\exp(-i\pi\e A/2)b(\e).
\end{equation}
With $M_0=A$, $M_{-1}=C$ and $M_1=-B$ the solution reads
\begin{equation}\label{hplsolution}
 f^{(w)}=\sum_{n=0}^w\ \sum_{a_1,\ldots,a_n\in\{0,1,-1\}}
 H_{a_1,\ldots,a_n}(z)\,M_{a_1}\cdots M_{a_n}\widehat b_{w-n}.
\end{equation}
The minus sign in $M_1$ follows from $\dd\log(1-z)=-\dd z/(1-z)$.

The nine-line sector also occurs in the differential equations for integrals with more propagators. To see why their finite parts can be written in terms of $H_{\vec w}(x)$ with indices $0,-1$, consider the two canonical integrals which are odd under $z\to-z$ at fixed $\log x$. For this discussion we normalize them as
\begin{equation}\label{wheel}
 f_{\rm o,1}=\e^8 z\,J_{258}(x,\e),\qquad
 f_{\rm o,2}=\e^8 z\,x^{-1-4\e}J_{258}(1/x,\e).
\end{equation}
The second integral involves $J_{258}$ with $s$ and $t$ interchanged. The factor $x^{-1-4\e}$ follows from~\eqref{cross} since all nine propagators have unit powers. Both canonical integrals start at order $\e^8$, as shown in appendix~\ref{app:bc}. The factor of $\e$ in~\eqref{canonical} delays their contribution to the even integrals until order $\e^9$. In the transformation back to the 493 original integrals the coefficients have poles of order at most eight in $\e$. Terms of order $\e^9$ in the even components therefore cannot affect any finite part. The coefficients of the two odd components have poles of order at most six, except for $1/(\e^8 z)$ in $J_{258}$. Thus the three dotted integrals can also be written in terms of HPLs of $x$ through the finite part. For uniformity we use $z$ for all four integrals of this sector.
\section{Analytic results and checks}\label{sec:checks}
\subsection{Results for the master integrals}
We provide two ancillary \textit{Mathematica} files. The first, \file{Integrals.m}, specifies the propagators and indices of $J_1,\ldots,J_{493}$. The second, \file{Results.m}, gives their Laurent expansions in the same order, including the integration constants. Let \file{defs} and \file{vals} denote the respective outputs of \file{Get}. For $J_i$, \file{defs["Orders"][[i]]} gives the range of powers of $\e$, including both endpoints and any vanishing coefficients. Within this range, \file{Coefficient[vals[[i]],eps,k]} gives the coefficient of $\e^k$. For example, the range for $J_{104}$ starts at $\e^{-5}$, whereas its leading pole is $1/(4\e^4)$. Where available, we include positive powers of $\e$ from the individual sector solutions. We use \file{H} for the HPLs and \file{z53} for $\zeta_{5,3}$.

The full system of canonical differential equations, the definitions of the UT basis and the analytic results for all 742 basis integrals through weight eight are available from the author upon request.

For the five-propagator integral $J_1$, the nonzero indices are $2,1,2,2,2$ on $04,25,46,57,67$, respectively. By repeated use of~\eqref{bubble}, we obtain
\begin{equation}
 J_1=\frac{1}{\e^4}-\frac{\pi^2}{3\e^2}
 -\frac{184\zeta_3}{3\e}-\frac{43\pi^4}{45}+O(\e).
\end{equation}
To obtain the finite part of $J_{104}$ from~\eqref{dot} we need one more term in the expansion of $f_2$ in~\eqref{f2series}. Denoting coefficient extraction by square brackets, we find
\begin{align}
 {[\e^4]f_2}={}&184 H_{0,0,0,0}+40 H_{-1,0,0,0}
 +40 H_{0,-1,0,0}-8 H_{-1,-1,0,0}\nonumber\\
 &+\pi^2\left(\frac83 H_{0,0}+8H_{-1,0}
 +20H_{0,-1}-4H_{-1,-1}\right)\nonumber\\
 &+\zeta_3\left(\frac{352}3 H_0-8 H_{-1}\right)-\frac{31\pi^4}{18}.
\end{align}
Each term has weight four. Expanding the rational prefactors in~\eqref{dot} also generates terms of lower weight in the original integrals. For example,
\begin{align}
 J_{104}&=\frac{1}{4\e^4}+\frac{1}{\e^3}\left(\frac{11}{4}-H_0\right)
 +\frac{1}{\e^2}\left(\frac{79}{4}+\frac{5\pi^2}{12}-11H_0+4H_{0,0}\right)+O(\e^{-1}),\nonumber\\
 J_{105}&=-\frac{1}{9x\e^5}+\frac{1}{x\e^4}\left(-\frac49+\frac13H_0\right)
 +\frac{1}{x\e^3}\left(-\frac43+\frac{\pi^2}{27}+\frac43 H_0-H_{0,0}\right)+O(\e^{-2}).
\end{align}

For the scalar ladder in figure~\ref{fig:tops}$(a)$, the combination $\e^8 x J_{461}$ has uniform transcendental weight. The first four terms read
\begin{align}
 xJ_{461}={}&\frac{4}{9\e^8}-\frac{31 H_0}{24\e^7}
 +\frac1{\e^6}\left(\frac{29}9 H_{0,0}-\frac{187\pi^2}{432}\right)\nonumber\\
 &+\frac1{\e^5}\left(-\frac{46}9H_{0,0,0}-\frac{10}9H_{-1,0,0}
 +\frac{163\pi^2}{72}H_0-\frac{5\pi^2}9H_{-1}-\frac{1169}{216}\zeta_3\right)
 +O(\e^{-4}).\label{lad}
\end{align}
The normalization of the ladder in eq.~(15) of ref.~\cite{Cesinger} differs from ours. After interchanging the labels of the third and fourth external legs, the relation is
\begin{equation}
 B^{(4)}(x)=x^{1+4\e}J_{461}(x,\e).
\end{equation}
For instance, the coefficient of $\e^{-7}$ in $B^{(4)}$ is
$(-31/24+16/9)H_0=35H_0/72$. The multiple zeta value denoted by $\zeta_{3,5}$ in ref.~\cite{Cesinger} is $\zeta_{5,3}$ in our convention. Expanding the prefactor and using the shuffle relations of HPLs, we find analytic agreement from $\e^{-8}$ through $\e^1$.

For comparison, the scalar integral of figure~\ref{fig:tops}$(f)$ has the expansion
\begin{align}
 x^3J_{485}={}&\frac{8(1+x)}{9\e^8}
 +\frac{1}{\e^7}\left[\frac{67(1+x)}{48}-\frac{149+107x}{72}H_0\right]\nonumber\\
 &+\frac{1}{\e^6}\left[\frac{133+49x}{36}H_{0,0}
 -\frac{51+16x}{12}H_0
 -(1+x)\left(\frac{1061}{288}+\frac{235\pi^2}{216}\right)\right]
 +O(\e^{-5}).
\end{align}
In this case the coefficient of $\e^{-7}$ contains both a rational function and a logarithm. As shown in table~\ref{tab:point}, the four remaining thirteen-propagator scalar integrals have the same leading pole, $4/(9x^2\e^8)$.

\subsection{Checks of the results}
We verified the inverse transformations between the original and canonical bases and the projections of the individual families onto the common system. For each integral we reconstructed the poles and finite part from the combined differential equations and compared them analytically with the result obtained in the individual sectors. In doing so we kept the terms proportional to products of zeta values, which are essential for checking the boundary constants. We also verified the three relations in~\eqref{three} through all common orders in $\e$.

As a separate check we permuted the four internal regions and applied the symmetries of the external square that interchange $s$ and $t$. This maps eight pairs of integrals into each other and leaves 21 further index vectors invariant up to relabelling. We verified all 29 crossing relations analytically, including the scale factor in~\eqref{cross}, for all 227 coefficients involved. For $J_{258},\ldots,J_{261}$ we also checked analytically that all the coefficients supplied are real for $x>0$. Under complex conjugation $z$ goes to $-z$, with $\log(-z)=\log z-i\pi$ on our branch.

\begin{table}[t]
\centering
\begin{tabular}{@{}clrr@{}}
\toprule
Family & Integral & $[\e^{-8}]J_i(x,\e)$ & $[\e^0]J_i(2/3,\e)$\\
\midrule
$a$ & $J_{461}$ & $4/(9x)$       & $9426.208703044035110731$\\
$c$ & $J_{465}$ & $4/(9x^2)$     & $-22594.156842973002362737$\\
$e$ & $J_{470}$ & $4/(9x^2)$     & $52464.131206144059791649$\\
$b$ & $J_{475}$ & $4/(9x^2)$     & $27364.063614976732447447$\\
$d$ & $J_{480}$ & $4/(9x^2)$     & $51246.667809011892635308$\\
$f$ & $J_{485}$ & $8(1+x)/(9x^3)$ & $-45120.493781959222426307$\\
\bottomrule
\end{tabular}
\caption{Leading poles and finite parts of the scalar integrals in figure~\ref{fig:tops}. All thirteen propagators have unit powers. The third column is given for arbitrary $x$. The last column is evaluated at $s=-1$ and $t=-2/3$.}
\label{tab:point}
\end{table}
For a numerical check, we choose $s=-1$ and $t=-2/3$. We expand the HPLs in powers and logarithms of the argument using their defining kernels. We compare with a separate solution of the common system in $z$ at the same point. For the latter we write $z=i r$ and divide the two odd integrals by $i$. The integration kernels can then be chosen to be real,
\begin{equation}
 \frac{\dd r}{r},\qquad\frac{\dd r}{1+r^2},\qquad
 \frac{r\,\dd r}{1+r^2}.
\end{equation}
For all 3186 coefficients of nonpositive powers of $\e$, both evaluations agree with the values from the individual families to within $5\times10^{-37}$, the rounding error for 36 decimal places. Table~\ref{tab:point} gives the results for the six scalar integrals of figure~\ref{fig:tops}. For the finite nine-propagator integral we find
\begin{equation}
 J_{258}(2/3,\e)=192.401151069903341062\ldots+O(\e).
\end{equation}
At $x=1/4$ we also evaluated the original sector solutions and the final HPL expressions separately. Using 100 decimal places for the values of the iterated integrals, we found that the largest absolute difference over all 4202 Laurent coefficients, including the positive powers of $\e$ supplied for individual integrals, was below $2\times 10^{-94}$. These comparisons test the matching of the families and the conversion to HPLs. The calculations share the underlying IBP reductions.

We checked $J_{258}$ independently by integrating its Feynman parameters directly at $D=4$. With $\alpha_{67}=1$ and $\mathcal F_{\rm Sym}=\mathcal F_s+x\mathcal F_t$, we obtained
\begin{equation}
 J_{258}(x,0)=\int_{\mathbb R_+^8}
 \frac{\prod_{(i,j)\in E_{258}\setminus\{(6,7)\}}\dd\alpha_{ij}}{\mathcal U(\mathcal F_s+x\mathcal F_t)} .
\end{equation}
Here $E_{258}$ denotes the nine lines of~\eqref{nineden}. We split the logarithmic parameter space into regions according to the largest monomials of $\mathcal U$ and $\mathcal F_s+\mathcal F_t$. Triangulation gives 3581 simplicial cones. After extracting the logarithmic measure, we find a strictly positive net power along every ray. This establishes convergence for $x>0$. With $2^{17}$ lattice points per cone and 32 independent random shifts we find $192.4014\pm0.0010$ at $x=2/3$ and $279.4781\pm0.0018$ at $x=1/4$. The uncertainties are standard errors of the mean over the shifts. The analytic result at the second point is $279.4775715746438\ldots$. Both values agree within one standard error.

For the scalar ladder we performed a separate calculation in Feynman parameters at the symmetric point $s=t=-1$. Writing the Symanzik polynomials as $\mathcal U$ and $\mathcal F_{\rm Sym}$, the integral at this point is
\begin{equation}\label{param}
 J_{461}(1,\e)=e^{4\gamma_{\rm E}\e}\Gamma(5+4\e)
 \int_0^\infty\!\prod_{j=1}^{13}\dd\alpha_j\,
 \delta\left(1-\sum_j\alpha_j\right)
 \frac{\mathcal U^{3+5\e}}{\mathcal F_{\rm Sym}^{5+4\e}} .
\end{equation}
After subtracting the endpoint singularities in parameter space we expand the remaining integrands in $\e$. Partial fraction decomposition and successive integrations give products of iterated integrals, which we evaluate by series expansion. This calculation is independent of the ladder differential equations. We obtain
\begin{align}
 [\e^{-1}]J_{461}(1,\e)&=191.454418090766159572737013431967\ldots,\nonumber\\
 [\e^{0}]J_{461}(1,\e)&=6136.993511237527474533321821672373\ldots .
\end{align}
We find agreement for all the poles and the finite part.

\subsection{Comparison with the planar four-gluon amplitude}\label{sec:bdscheck}
We compare our results with the integrals entering the planar four-gluon amplitude in $\mathcal N=4$ super Yang--Mills theory. We use the labels of eq.~(4.1) of ref.~\cite{Bern} and denote by $I_i(x,\e)$ a single ordering at $\mu^2=-s$, before multiplication by the graph weight. Three of the eight integrals follow directly from our results,
\begin{equation}
 I_a=xJ_{461},\qquad I_{d_2}=xJ_{434},\qquad I_{f_2}=x^2J_{449}.
\end{equation}
We compared these expressions with the single poles and finite parts in ref.~\cite{Salvatori}. To recover the higher poles we first keep $\mu$ fixed. Under $(s,t)\to(\lambda s,\lambda t)$ each integral scales as $\lambda^{-4\e}$, so differentiating the coefficient of $\e^k$ with respect to $\log\lambda$ gives $-4$ times the coefficient of $\e^{k-1}$. After converting the HPLs to a common argument we find analytic agreement from $\e^{-8}$ to $\e^0$.

The other five integrals contain numerators and are outside our list of 493 integrals. For this comparison we assume that $\e^8 I_i$ is a linear combination of canonical integrals with rational coefficients independent of $x$ and $\e$. For $I_c$, $I_d$ and $I_e$ we determined the coefficients from uncut IBP reductions at sample points and checked them at additional points.

For $I_b$ and $I_f$ we used the leading IBP equations at large $\e$ and imposed bounds on the powers and logarithms in the Regge limit. More precisely, at $\mu^2=-t$ we assumed that the leading power as $x\to0$ for either ordering of $\e^8 I_i$ is a linear combination of
\[
 1,\quad \tau,\quad \tau^2,\quad \tau^3,\quad
 e^{-\tau},\quad \tau e^{-\tau},\quad e^{-2\tau},
 \qquad \tau=\e\log x .
\]
For the ordering $x^{4\e}I_i(x,\e)$, we fix the weight-zero coefficient of the constant function $1$ by expansion by regions. It is $383/144$ for $I_b$ and $-353/144$ for $I_f$. The resulting projections still contain 13 and 14 free parameters. We checked that all of them drop out of the Laurent expansions through the finite part for general $x$. Under these assumptions each of the five numerator integrals agrees with ref.~\cite{Salvatori}. A full IBP reduction of these integrals at generic $x$ and $D$ remains to be carried out.

Let $M=1+\sum_{\ell\geq1}a^\ell M_\ell$ be the amplitude divided by its tree value, with $a=2g^2$ in the conventions of ref.~\cite{Salvatori}. For the amplitude and the lower-loop terms we choose $\mu^2=-t$. For $i=(a,b,c,d,e,f,d_2,f_2)$ we use the weights $(1,2,2,1,4,2,-2,-1)$, respectively~\cite{Bern}. Denoting these weights by $w_i$, we obtain
\begin{equation}
 M_4=\frac1{16}\sum_i w_i\big[x^{4\e}I_i(x,\e)
                  +(1-\delta_{i f_2})I_i(1/x,\e)\big] .
\end{equation}
The factor $x^{4\e}$ accounts for the change of scale in the first ordering. The crossing-symmetric integral $I_{f_2}$ occurs only once. The sum agrees with ref.~\cite{Salvatori} through the finite term for arbitrary $x>0$.

The coefficient of $a^4$ in $\log M$ is
\begin{equation}
 L_4=M_4-M_1 M_3-\frac12 M_2^2+M_1^2 M_2-\frac14 M_1^4.
\end{equation}
We keep $M_1$, $M_2$ and $M_3$ through orders $\e^6$, $\e^4$ and $\e^2$, respectively, and check the lower-loop results against ref.~\cite{Salvatori} in the same convention. Using the shuffle relations, we find that the poles from $\e^{-8}$ to $\e^{-3}$ cancel. Writing the four-loop function in the Bern--Dixon--Smirnov (BDS) iteration~\cite{BDS} as $f^{(4)}(\e)=f_0^{(4)}+\e f_1^{(4)}+\e^2 f_2^{(4)}$, we find
\begin{align}
 L_4-\big(f_0^{(4)}+\e f_1^{(4)}\big)M_1(4\e)
 &= K_4+O(\e),\nonumber\\
 K_4&=-\frac{40819}{84000}\zeta_2^4+\frac{65}{8}\zeta_2\zeta_3^2
 +13\zeta_3\zeta_5+\frac35\zeta_{5,3}.
 \label{eq:kfour}
\end{align}
From the double and single poles we obtain
\begin{equation}
 f_0^{(4)}=-\frac{219}{8}\zeta_6-\zeta_3^2,\qquad
 f_1^{(4)}=-\frac{75}{2}\zeta_7-32\zeta_2\zeta_5-48\zeta_3\zeta_4.
\end{equation}
Since $M_1(4\e)=-1/(8\e^2)+O(\e^{-1})$, the four-point amplitude fixes only the combination $K_4=C^{(4)}-f_2^{(4)}/8$ of the BDS constants~\cite{BDS}. The value of $K_4$ agrees with eq.~(13) of ref.~\cite{Salvatori}. In the expansion in $g^2$ the coefficient $16K_4$ agrees with the prediction for $c_4^{(4)}$ in eq.~(22) of ref.~\cite{Basso}.

\section{Conclusions}
We have calculated 493 planar four-loop massless four-point integrals through the finite part, including 33 integrals with thirteen propagators. At generic $x$ and $D$, three identities leave 490 independent integrals over $\KK$. Including their derivatives at fixed external ordering gives a closed system of 742 master integrals. This count refers to the integrals studied here. We determined the boundary constants through weight eight from regularity at $s+t=0$ and simpler single-scale integrals. For 489 integrals the results involve only HPLs of $t/s$ with indices $0,-1$. For the remaining four we use HPLs of $i\sqrt{t/s}$.

Three scalar integrals in the planar four-gluon amplitude in $\mathcal N=4$ super Yang--Mills theory~\cite{Bern} follow directly from our results and agree with ref.~\cite{Salvatori}. For the five numerator integrals the comparison relies on the assumptions in section~\ref{sec:bdscheck}. With these projections the sum reproduces the BDS iteration through the finite part and the four-point constant predicted in ref.~\cite{Basso}.

In massless QCD, the integrals presented here can be used to calculate planar contributions to the four-loop amplitudes for $qg\to qg$ and $gg\to gg$. An interesting application would be to extend the three-loop studies of the high-energy limit~\cite{GG,QG}. After continuation to $s>0$ and $t<0$, the expansion of the HPLs at small $|t|/s$ gives the powers of $\log(s/(-t))$.
\acknowledgments
We thank Xuhang Jiang for helpful discussions. This work was supported by the National Natural Science Foundation of China under Grant No.~12622504 and by the Guangdong Basic and Applied Basic Research Foundation under Grant No.~2025B1515020009.

We used OpenAI Codex to help write and run the code for the calculations and checks and to assist in drafting and editing the manuscript. We take full responsibility for the results and the text.
\appendix
\section{Reduction and matching of the integral families}\label{app:assembly}
\subsection{Reduction of sectors}
We represent each distinct denominator $Q_{ij}$ by a single edge, irrespective of its power. To bound the number of denominators we add the four edges of the external square and join a ninth vertex to its corners from the outside. There are at most 21 edges in this planar graph. Removing the eight auxiliary edges gives the bound of thirteen. We select between five and thirteen of the 22 denominators. We require each internal vertex to have degree at least two and both members of at least one opposite external pair, $(0,2)$ or $(1,3)$, to be incident on a propagator. The discarded graphs contain a scaleless integration or have no external scale. Identifying permutations of the four internal vertices and dihedral symmetries of the external square gives 17457 graphs, of which 4566 are planar with the specified external ordering. We eliminate 4262 of them by scale arguments, convolution or polynomial IBP in the Lee--Pomeransky representation~\cite{LP}. For another 49, the scalar integral with unit indices reduces to subtopologies. Of the 38 planar graphs with thirteen denominators, six survive these tests. In total we retain the 255 sectors of table~\ref{tab:census}.

A useful criterion follows by contracting two-valent vertices. We write the resulting indices as $b_i-m_i h$, $h=D/2$, and set $\mathcal G=\mathcal U+\mathcal F_{\rm Sym}$ in terms of the Symanzik polynomials. We look for a vector field at most linear in the Feynman parameters, $V_i=c_i+\sum_j L_{ij}\alpha_j$, satisfying
\begin{equation}
 V\cdot\partial\mathcal G=\Big(1-\sum_i m_i L_{ii}\Big)\mathcal G .
\end{equation}
For $m_i>0$ we require $V_i=L_{ii}\alpha_i$, so that only propagators with integer powers can lose a unit of power. Integrating the divergence against $\prod_i\alpha_i^{b_i-m_i h-1}\mathcal G^{-h}$ leaves the coefficient $\sum_i L_{ii}b_i-h$ on the original integral. The other terms lower one integer power or transfer a power from $i$ to $j$. If the transfers contain no cycles, we can order the propagators so that each step lowers the first index that changes. For generic $D$ we can therefore iterate the identity until an integer power reaches zero. For the 49 sectors tested only at unit powers the result applies to the scalar integral alone. This argument does not address general irreducible numerators.

\subsection{Off-diagonal terms of the differential equations}
Consider the seven master integrals $J_{341},\ldots,J_{347}$ in the ten-propagator sector \file{10_40}. Their derivatives involve 76 further integrals from subtopologies. The maximal cut determines the homogeneous equations for the seven integrals. The integrals of the subtopologies vanish on the cut, so the matrix $H$ in~\eqref{couple} must be determined separately.

We extract a factor of $z$ from the column of $H$ multiplying the odd integral. From trial reductions at 32 values of $x$ for each of three values of $\e$, we infer an ansatz for the remaining coefficients as linear combinations of
\begin{equation}
 x^{-2},\quad x^{-1},\quad 1,\quad x,\quad (1+x)^{-1},\quad (1+x)^{-2},
\end{equation}
with the term proportional to $x$ absent in the odd column. At fixed $\e$, six values of $x$ suffice to determine the $x$ dependence within this ansatz. We used uncut IBP reductions at $\e=-11$ and 31 primes to reconstruct the constant off-diagonal residues in~\eqref{couple}. We checked them with eleven further primes. After a constant change of canonical basis, all $3\times7\times76$ coefficients of the off-diagonal residues agreed with the result obtained by reconstructing the full differential equations. The two reconstructions use the same IBP identities.

\subsection{Matching the eight families}
We first identify integrals related by changes of integration variables or permutations of Feynman parameters at fixed $s$ and $t$. We then compare their derivatives in the two families. In the notation of section~\ref{sec:systems}, if a row of rational coefficients $\lambda(x,\e)$ gives a relation $\lambda r=0$, its derivative gives
\begin{equation}\label{row}
 (\Delta\lambda+\lambda D_r)r=0 .
\end{equation}
We repeat the procedure until differentiation produces no new relations.

\begin{table}[ht]
\centering
\begin{tabular}{@{}lrrrrrrrrr@{}}
\toprule
Family & $e$ & $f$ & $b$ & $d$ & $c$ & $d_2$ & $f_2$ & $a$ & Total\\
\midrule
Before matching &428&409&267&229&211&115&158&88&1905\\
New integrals &428&139&70&24&39&0&0&19&719\\
\bottomrule
\end{tabular}
\caption{Number of master integrals at fixed external ordering. The second row counts the integrals added as we include the families from left to right, before imposing boundary conditions.}
\label{tab:assembly}
\end{table}

The eight families give 1905 integrals before matching and 810 after the first identification. Comparing derivatives and applying~\eqref{row} yields 91 independent relations, leaving 719 integrals as shown in table~\ref{tab:assembly}. As a check, we express each local canonical basis as a constant linear combination of the common canonical integrals. These combinations reproduce both the local differential equations and the boundary values through weight eight.

\subsection{Relations from regularity}\label{sec:regular}
Before fixing the integration constants, we can use regularity at $x=-1$ to reduce the number of integrals. Let $f$ be the column of 719 canonical integrals and $k$ a constant row satisfying
$k A=-8k$ and $k B=k C=4k$. Equation~\eqref{canonical} then gives
\begin{equation}
 k f=c(\e)\left(\frac{1+x}{x}\right)^{4\e}.
\end{equation}
For generic $\e$ the right-hand side has a branch point at $x=-1$ unless $c(\e)=0$. We find two independent rows $k$ of this type. Together with the seven-propagator identity in~\eqref{three}, the two resulting relations reduce the number of integrals from 719 to 716.

\subsection{The eighteen additional integrals}\label{sec:extra}
The 716 integrals just obtained suffice for 475 of the 493 integrals in our list. To see which integrals are missing, we compare the two sets at the same $x$, keeping the full dependence on $\e$. Of the 390 two-scale integrals, we identify 352 directly and 21 by differentiating known relations. For $J_{197},J_{208},J_{209}$ we must also restore the factors from the one-loop bubbles. This accounts for 376 two-scale integrals. The remaining fourteen, together with the four single-scale integrals $J_{84}$, $J_{90}$, $J_{279}$ and $J_{286}$, are given in table~\ref{tab:18}.

\begin{table}[ht]
\centering
\begin{tabular}{@{}lll@{}}
\toprule
Auxiliary system & Additional integrals in the list & New masters\\
\midrule
\file{8_33}  & $J_{104},J_{105}$ & 2\\
\file{11_10} & $J_{279},J_{293},J_{385},J_{386},J_{387}$ & 12\\
\file{11_14} & $J_{84},J_{90},J_{182},J_{183},J_{184},J_{185},J_{227},J_{286}$ & 12\\
              & $J_{399},J_{400},J_{401}$ & \\
\bottomrule
\end{tabular}
\caption{The eighteen additional integrals grouped by the system used to calculate them. The last column counts all additional master integrals needed to close the differential equations, including those from subtopologies.}
\label{tab:18}
\end{table}

Each auxiliary system contains the integrals of the indicated sector and the subtopologies needed for their differential equations. For \file{8_33} we already know $J_{11}$ and need only $J_{104}$ and $\widetilde J_{104}$ of~\eqref{eight}. Moving the dot from $Q_{04}$ to $Q_{27}$ by IBP gives
\begin{align}
 J_{105}={}&\frac{\widetilde J_{104}}3
 -\frac{(2\e-1)(5\e-1)}{6\e x}J_{104}\nonumber\\
 &+\frac{(2\e-1)(4\e-1)(5\e-3)(5\e-2)(5\e-1)}
 {18\e^3x(3\e-1)}J_{11}.\label{example105}
\end{align}

To illustrate the matching for the two eleven-line sectors, consider their scalar integrals $J_{385}$ (\file{11_10}) and $J_{399}$ (\file{11_14}). Their denominators are
\begin{align*}
 D_{385}&=Q_{04}Q_{05}Q_{14}Q_{16}Q_{25}Q_{26}Q_{35}Q_{45}Q_{47}Q_{56}Q_{67},\\
 D_{399}&=Q_{04}Q_{05}Q_{14}Q_{16}Q_{25}Q_{27}Q_{35}Q_{45}Q_{46}Q_{56}Q_{67}.
\end{align*}
Only two lines differ. The differential equations for \file{11_14} involve 78 integrals, of which 66 are already known from the eight families. Of the twelve new integrals, three have eleven lines. They are the scalar integral $J_{399}$ and the integrals $J_{400}$ and $J_{401}$ with a dot on $Q_{56}$ and $Q_{46}$, respectively.

The other nine belong to subtopologies. For example, cancelling $Q_{14}$ and $Q_{45}$ in $D_{399}$ gives a nine-line integral. We obtain the same denominator from $J_{182}$ by the relabelling
\[
 X_1\leftrightarrow X_3,\qquad X_4\leftrightarrow X_5,\qquad X_6\leftrightarrow X_7 .
\]
This permutation preserves $s$ and $t$. Applied to $J_{183}$ and $J_{184}$, it takes the squared propagators $Q_{04}$ and $Q_{14}$ into $Q_{05}$ and $Q_{35}$, respectively. In the local IBP reduction the two dots are instead chosen on $Q_{56}$ and $Q_{46}$. The change of basis for the dotted integrals also involves simpler integrals, as in~\eqref{example105}.

For \file{11_10} the corresponding system contains 51 integrals, of which 13 remain after matching common subtopologies. The crossed version of the seven-propagator identity eliminates one of these 13. Thus the three systems enlarge the 716-integral basis by $2+12+12=26$ integrals. Eighteen suffice to express the remaining $J_i$ and eight more are required for their derivatives.

\subsection{Closure under differentiation}\label{sec:closure}
As a check on the counting in section~\ref{sec:combine}, we start directly from $J_1,\ldots,J_{493}$, without adjoining the 716 master integrals of the eight families. We express each $J_i$ in the canonical basis and use~\eqref{canonical} to differentiate it. Writing $\partial_z f=\Omega f$ and denoting the row of coefficients of $J_i$ by $q_i^{(0)}$, we obtain
\begin{equation}
 \frac{1}{k!}\frac{\partial^k J_i}{\partial z^k}=q_i^{(k)} f,\qquad
 q_i^{(k+1)}=\frac{\partial_z q_i^{(k)}+q_i^{(k)}\Omega}{k+1}.
 \label{eq:derivativecheck}
\end{equation}
We order the rows first by $k$ and then by $i$, retaining a row whenever it increases the rank. Here we start with a smaller set than in section~\ref{sec:combine}, so we may need derivatives of order higher than two. At $(z,\e)=(5,17)$ modulo $1000003$, the rows through $k=12$ give a $742\times742$ minor with determinant $623768$. At $(-4,23)$ modulo $1000033$ the same determinant is $143373$. All denominators are nonzero at both points. This test concerns the rational coefficient matrix, independently of the boundary constants. The minor is nonzero at generic $z$ and $\e$. Since $\partial_z=-2z\,\partial_x$, changing from $z$ to $x$ derivatives amounts to an invertible triangular transformation at generic $z$. Together with the independence of the master integrals discussed in appendix~\ref{sec:rank}, this shows that the 493 integrals and their derivatives span the full 742-dimensional system.
\section{Boundary conditions for the combined system}\label{app:bc}
\subsection{Regularity conditions}
We start with the 719 integrals obtained in appendix~\ref{app:assembly}. To determine the behaviour of the two integrals in~\eqref{wheel} at small $x$, we examine the lower facets of the Newton polytope of $\mathcal U+\mathcal F_{\rm Sym}$ for each ordering~\cite{Pak}. We use \textsc{Normaliz}~\cite{Normaliz} for this step. For $J_{258}$ the six regions give the powers $0,-4\e,-4\e,1-3\e,1-3\e,2-6\e$. For $x^{-1-4\e}J_{258}(1/x,\e)$ they give $0,-4\e,-4\e,-3\e,-3\e,1-6\e$. In either case the factor $z$ rules out a constant at leading power in~\eqref{tangent}, even in the presence of logarithms.

The continuations to $x=-1$ above and below the origin lead to $z=-1$ and $z=1$, respectively. Let $S$ be diagonal with $-1$ on these two odd components and $+1$ elsewhere. The residues satisfy $C=SBS$. At $z=1$ we form linear combinations of the regularity conditions, denoted by $P=U B$, which eliminate the two odd columns. Thus $P S=P$. At $z=-1$ the corresponding combinations are $U S$, since $(U S)C=U B S=P$.

As shown below, the odd integrals vanish through weight seven. This can be checked successively using only $b_0,\ldots,b_6$. Their first contribution to the even integrals, at weight nine, is proportional to $B-C$ acting on the weight-eight odd components. We find $P(B-C)=0$. Thus this term drops out even from the imaginary part at order $\e^9$ needed to fix $b_8$. We can use~\eqref{eq:regstack} through weight eight with $X=A/2$ and $Y=(B+C)/2$ in the integration and $P$ in place of $Y$ in the regularity conditions. The equations with coefficient matrix $P$ have rank 419. Including those with coefficient matrix $PX$ increases the rank to 710. Setting the two odd boundary constants to zero leaves $719-710-2=7$ conditions to be supplied at each order.

\subsection{Single-scale integrals}
We fix one normalization by evaluating a product of two identical two-loop propagator integrals. With $-s=1$ we define the normalized one- and two-loop integrals
\begin{align}
 P_1&=\e(1-2\e)e^{\gamma_{\rm E}\e}G(1,1),\nonumber\\
 P_2&=2\e(2\e-1)(3\e-2)(3\e-1)e^{2\gamma_{\rm E}\e}G(1,1)G(\e,1).
\end{align}
In $J_4$ the integrations over $\ell_1,\ell_3$ and $\ell_2,\ell_4$ factorize. Each pair gives $e^{2\gamma_{\rm E}\e}G(2,2)G(2+\e,1)=P_2/\e^2$ by~\eqref{bubble}. We therefore find
\begin{equation}\label{gamma}
 \e^4 J_4=P_2^2=e^{4\gamma_{\rm E}\e}
 \left[\frac{\Gamma(1+2\e)\Gamma(1-\e)^3}{\Gamma(1-3\e)}\right]^2 .
\end{equation}
Five further conditions follow by comparing products of Gamma functions. For example, $J_{52}$ contains four one-loop bubbles, each with one squared propagator. Since $G(2,1)=(2\e-1)G(1,1)$, we have $\e^4J_{52}=P_1^4$. In $J_{12}$ two of the bubbles are replaced by one of the two-loop integrals in $J_4$. This gives $\e^4J_{12}=P_1^2P_2$ and hence
\begin{equation}\label{anchors}
 J_4 J_{52}=J_{12}^2 .
\end{equation}
At each order this relation fixes one coefficient of $\e^4 J_{52}$ in terms of those of $\e^4 J_4$ and $\e^4 J_{12}$ and the lower-order coefficients.

The other four relations follow from bubble and one-mass triangle integrals. For the numerator $Q_{37}$ in $J_5$ we also use the first moment of a bubble. With denominators $(-k^2)^a$ and $(-(k-p)^2)^b$, insertion of $k^\mu$ multiplies the scalar integral by $p^\mu(h-a)/(2h-a-b)$. Using $f_1$ of~\eqref{basis833} and writing
\[
 r_5=\frac{2(9\e^2-1)}{(1-2\e)(1+5\e)},\qquad
 r_{83}=3(2\e-1)^3(4\e-1),
\]
we obtain
\begin{align}
 J_1 J_{12}&=r_5 J_3 J_5,\qquad J_{52}J_{86}=J_{53}^2,\nonumber\\
 r_{83} f_1 J_4 J_{83}&=36\e^6 r_5 J_5 J_{17}^2,\nonumber\\
 6 f_1 J_9 J_{53}&=-\e^3 r_5 r_{83} J_5 J_8 J_{83}.
\end{align}

The sixth relation involves a two-loop propagator integral. Let $I(a)$ denote this integral with central propagator of power $a$ and four outer propagators of unit power. The external momentum satisfies $-p^2=1$, and we omit the common factor $e^{2\gamma_{\rm E}\e}$. Eliminating an integral with a squared outer propagator between the scale derivative and an IBP identity gives
\begin{align}
 (2h-3-a)I(a)={}&(2+a-h)I(a+1)+G(2,a)G(1,3+a-h)\nonumber\\
 &-G(1,1+a)G(2,3+a-h),\qquad h=D/2 .
\end{align}
The bubble integrations give
\[
 \begin{aligned}
 J_{113}&=e^{4\gamma_{\rm E}\e}G(1,1)^2 I(2\e),\\
 J_{29}&=e^{4\gamma_{\rm E}\e}G(2,2)G(2+\e,1) I(1+2\e).
 \end{aligned}
\]
Setting $a=2\e$ and restoring the bubble factors gives
\begin{align}
 3\e^2(1-3\e)(1-4\e)J_1 J_{113}
 & = 2(1-2\e)(3-5\e)(2-5\e)J_{11}\nonumber\\
 &\quad\times\big[(1-7\e)J_1+18\e(1-4\e)(1-5\e)J_{29}\big].
\end{align}
We take the rational leading coefficients of the single-scale integrals as input. After factoring out the leading powers of $\e$, the product relations are linear in the new coefficients at each higher order. Together with~\eqref{gamma} they supply the seven missing conditions.

\subsection{Additional integrals and the two odd components}
For each auxiliary system in table~\ref{tab:reg} we first substitute the constants already known from the common subtopologies. We then apply the two regularity conditions in~\eqref{eq:regstack} to the remaining integrals. For example, in \file{11_14} we know $78-12=66$ boundary constants at each order. The first equation fixes seven combinations of the remaining twelve constants, and the second fixes the other five.
\begin{table}[ht]
\centering
\begin{tabular}{@{}lrrrr@{}}
\toprule
Sector & Integrals & Unknown constants & First equation & Both equations\\
\midrule
\file{8_33}&3&2&1&2\\
\file{11_10}&51&13&7&13\\
\file{11_14}&78&12&7&12\\
\bottomrule
\end{tabular}
\caption{Number of boundary constants at each order before imposing the seven-line identity and its crossed counterpart. The last two columns give the number of independent conditions obtained from~\eqref{eq:regstack}.}
\label{tab:reg}
\end{table}

Finally, we check the order at which the two odd integrals in~\eqref{wheel} first contribute. Under $z\to-z$ with $\log x$ fixed, $A$ preserves parity and $B$ and $C$ are interchanged. The only term coupling even and odd integrals is proportional to $B-C$. Starting from the boundary coefficients $b_j$, we act successively with $X$ and $Y$. For every product $M$ of $n$ such matrices, including the identity for $n=0$, we find
\begin{equation}
 (B-C)M b_j=0\qquad(n+j\le6).
\end{equation}
The first nonzero terms occur for $n+j=7$. One further integration produces an odd component, and a second feeds it back into the even components. The two odd components therefore start at weight eight and affect the even components only from weight nine onwards.

As a numerical check of the projection with $P$, we evaluated the regularized HPLs at both endpoints by matching series from the two ends of each integration path at its midpoint. We then tested the original conditions $Bf|_{z=1}=0$ and $Cf|_{z=-1}=0$ on the full solution, including both odd components. Through weight eight the absolute residuals were below $10^{-100}$ for all 742 components.
\section{Relations among the integrals}\label{sec:rank}\label{sec:single-scale-proof}
The first two identities in~\eqref{three} follow from permutations. Exchanging the pairs of regions $(0,2)$, $(1,3)$, $(4,5)$ and $(6,7)$ maps $J_1$ onto $J_2$, including the squared propagators. For $J_6$ and $J_{11}$ we order the six Feynman parameters as in~\eqref{def}. Mapping parameters $1,\ldots,6$ of $J_6$ to positions $3,4,1,5,6,2$ of $J_{11}$ leaves both Symanzik polynomials unchanged.

For the third identity we perform the bubble integrations in $J_{21}$ and $J_{32}$. Apart from products of Gamma functions we obtain, respectively,
\begin{equation}
 F={}_3F_2\left(\begin{matrix}1,\,2\e,\,4\e-1\\1+\e,\,1+2\e\end{matrix}\,;1\right),
 \qquad R=\frac{I(\e)}{G(2,\e)G(1,1+2\e)} ,
\end{equation}
where $I$ is the two-loop propagator integral of appendix~\ref{app:bc}. In fact $J_{21}=K F$ and $J_{32}=K(2\e-1)R$ with
$K=e^{4\gamma_{\rm E}\e}G(1,1)^2G(1+\e,1)G(1+2\e,\e)$.
The three bubbles and the one-mass triangle in $J_{24}$ give
\[
 J_{24}=e^{4\gamma_{\rm E}\e}G(1,1)^3
 \frac{\Gamma(4\e-1)\Gamma(1-2\e)\Gamma(2-4\e)}
      {\Gamma(2\e)\Gamma(3-5\e)} .
\]
We shift $\e$ to $\e-1$ by summing a difference of consecutive terms in the series for $F$ and using dimensional recurrence for $I$~\cite{Tarasov,LeeDRA}. For $W(\e)=2F+(2\e-1)R$ the inhomogeneous terms cancel, giving
\begin{equation}
 W(\e-1)=-\frac{4(2\e-1)(4\e-5)(4\e-3)}{\e^2(2\e-3)}\,W(\e).
\end{equation}
Restoring the Gamma factors we find
\begin{equation}
 p(\e)=\frac{(1-3\e)(2J_{21}+J_{32})}{(1-2\e)J_{24}},
 \qquad p(\e-1)=p(\e).
\end{equation}
To fix the periodic function, we use
\[
 F=2\e^2\int_0^1\!\dd t\int_0^1\!\dd u\,
 t^{2\e-1}(1-u)^{\e-1}(1-tu)^{1-4\e}.
\]
In the strip $-1/2<\Re\e<2/3$ one subtraction at each singular endpoint suffices. At $t=u=1$ the radial power is $1-3\e$. In the five-parameter representation of $I(\e)$ the only radial powers requiring subtraction are $\e-1$ and $2\e-1$. At most two such singular regions are nested. The Gamma factors in $p$ cancel the resulting poles at zero and the remaining Gamma poles in the strip. The subtracted integrals grow at most polynomially on closed substrips. Stirling's formula then bounds $p$ by a polynomial times $\exp(\pi|\Im\e|)$. Since the strip is wider than one period, $p$ is entire and all nonconstant Fourier modes vanish. Using $F(0)=1$ and $I(\e)\sim1/(3\e^2)$, we obtain the leading poles
\begin{equation}
 \lim_{\e\to0}\e^3\bigl(J_{21},J_{24},J_{32}\bigr)
 =-\frac{1}{16}\bigl(1,4,2\bigr),
\end{equation}
which give $p(0)=1$ and hence $p(\e)=1$.

We briefly describe the independence test at generic $D$. For the single-scale integrals we set the scale to unity, remove $e^{4\gamma_{\rm E}\e}$ and use dimensional recurrences. We check the shifts against the uncut differential equations, fixing their action on the physical solution by regularity on both continuations and the known shifts of simpler integrals. We find 25 independent Gamma products by comparing their shift ratios and applying the reflection formula. A dependence of a further integral on those already included would give rational solutions of the corresponding inhomogeneous shift equations. We exclude such solutions for 69 scalar equations and two irreducible pairs by bounding the possible poles and the degree at infinity. In one exceptional case a double pole at $\e=1/2$ excludes the putative relation. This gives $25+69+4+1=99$ independent functions at unit scale. The two orderings use 97 and 55 independent combinations of these functions. Their ranks add since $1$ and $x^{-4\e}$ have different monodromies around $x=0$.

For the two-scale integrals we work over $\Q(z,\e)$. After clearing denominators we compare HPL words in~\eqref{hplsolution}, using $\log(z/i)=\tfrac12\log x$ at the lower limit. The words are linearly independent over $\mathbb C(z)$, as follows by differentiation and comparison of residues. Thus a relation must annihilate every product of residues acting on $b(\e)$, including the empty product. The space of such rows is invariant under right multiplication by $A,B,C$.

Products containing $B$, $C$ or $A(A+8\,\mathbf 1)$ have vanishing single-scale rows. Their action on the boundary coefficients constrains the leading term of a relation projected onto the 590 two-scale integrals. We use weights $0,2,3$ if $\zeta_3\notin\Q+\Q\zeta_2$, and weights $0,2,4$ otherwise, since $\zeta_2$ is transcendental. In both cases the rank is 583. The seven-dimensional kernel lies in the sum of the simultaneous left eigenspaces of the two-scale blocks with eigenvalues $(\lambda_A,\lambda_B,\lambda_C)=(-8,4,4),(-8,1,1),(-2,1,1)$.

To see why a nonzero relation would require an exact eigenrow, consider polynomials in the three blocks that vanish on all three triples. Acting on a projected relation, each such matrix raises its leading power of $\e$. The spans of products of $n$ such matrices form a descending chain and hence stabilize. The stable span annihilates every projected relation, since it raises the leading power by arbitrarily many orders. The last nonzero image of the relation space is therefore killed by all these polynomials. In particular the three blocks commute on this image and satisfy square-free polynomials there, so they have a common left eigenrow $p$. Multiplying the corresponding full relation by $B(A-\lambda_A\mathbf 1)$ gives a purely single-scale relation. The map from $p$ to its coefficients has ranks $4,4,5$ on the three eigenspaces of dimensions $4,4,5$, respectively. Single-scale independence then forces $p=0$. This gives $97+55+590=742$ independent integrals.

Of the 493 integrals, 103 are single-scale and have rank $91+9=100$ after restoring the scale factors. For example, $J_{26}=x^{1-4\e}J_{41}$ identifies two unit-scale values, while the two integrals are independent over $\KK$. The 390 two-scale integrals are independent modulo the single-scale ones. Equivalently, the projection onto the first 716 masters has rank 472 for the 475 integrals it covers, and the eighteen integrals in table~\ref{tab:18} add eighteen independent directions. The rank is therefore 490 over $\KK$. The detailed derivation and the programs for checking these ranks are available from the author upon request.

\end{document}